\pdfoutput=1 
\documentclass[lettersize,journal]{IEEEtran}
\usepackage{amsmath,amsfonts}
\usepackage{algorithmic}
\usepackage{algorithm}
\usepackage{array}
\usepackage{textcomp}
\usepackage{stfloats}
\usepackage{url}
\usepackage{verbatim}
\usepackage{graphicx}
\usepackage{cite}
\usepackage{multirow}
\usepackage{makecell}
\usepackage{pifont}
\usepackage{caption}
\usepackage{subcaption}
\usepackage[most]{tcolorbox}
\usepackage{colortbl,hhline}
\usepackage[normalem]{ulem}
\usepackage{float}
\usepackage{fontawesome}
\usepackage{subfiles}
\usepackage{booktabs}
\usepackage{bm}
\usepackage{fontawesome}
\usepackage{threeparttable}
\usepackage{tabularx}

\newcolumntype{P}[1]{>{\centering\arraybackslash}p{#1}}

\usepackage[colorlinks,linkcolor=blue,anchorcolor=blue,citecolor=blue]{hyperref}

\usepackage[most]{tcolorbox}

\definecolor{lightgrayline}{gray}{0.85}

\newtcolorbox{findingbox}{
    colback=blue!5,
    colframe=blue!50!black,
    boxrule=0.5pt,
    arc=2mm,
    left=2mm,
    right=2mm,
    top=1mm,
    bottom=1mm
}

\begin{document}

\title{Beyond the Protocol: Understanding and Addressing Issues in Model Context Protocol Application Development}

\author{Yujian Liu, Guancheng Lu, Jacky Wai Keung, Xiao Yu, Xing Hu, Xin Xia
\thanks{Yujian Liu, Xiao Yu, Xing Hu, and Xin Xia are with the State Key Laboratory of Blockchain and Data Security, Zhejiang University, Hangzhou, China.  E-mail: liuyujian@zju.edu.cn, xiao.yu@zju.edu.cn, xinghu@zju.edu.cn, and xin.xia@acm.org. Guancheng Lu is with School of Artificial Intelligence, Wuhan University of Technology, Wuhan, China. E-mail: guanchenglu@whut.edu.cn.
Jacky Wai Keung is with Department of Computer Science, City University of Hong Kong, Hong Kong, China. E-mail: jacky.keung@cityu.edu.hk. }
}

\maketitle

\begin{abstract} 
The Model Context Protocol (MCP) provides a standardized interface for integrating Large Language Model (LLM) applications with external tools and data sources. However, developers using MCP SDKs and development frameworks still encounter challenges related to framework usage, environment configuration, dependency compatibility, and component interactions. To systematically understand these challenges, we analyze 485 developer-reported GitHub issues from four MCP SDK and framework repositories. We construct taxonomies comprising seven symptom categories and ten root cause categories, and investigate their distributions, associations, temporal evolution, discussion activity, and closure characteristics. Our findings show that Functional Failure, Connection Failure, and Build Failure are the most common symptoms, collectively accounting for 87\% of the issues, while Framework Usage Deviation, Configuration Error, and Server Implementation Error are the leading root causes, accounting for 57\%. Symptoms and root causes exhibit many-to-many relationships, and the proportions of several issue categories change over time. Furthermore, issues often involve multiple rounds of community discussion, and some remain open for extended periods, highlighting the potential value of providing timely fix recommendations. To this end, we propose \textit{MCPFix}, a documentation-guided strategy that independently analyzes multiple potential root causes and synthesizes fix recommendations using official framework documentation. Experimental results show that \textit{MCPFix} improves the fix recommendation accuracy of three LLMs by 52.38\%–67.74\% relative to directly generating solutions from issue reports. Finally, we derive practical implications for developers, framework maintainers, and researchers based on our empirical findings.

\end{abstract}


\section{Introduction}

In recent years, the rapid advancement of Large Language Models (LLMs) has expanded AI applications beyond traditional text generation to tool invocation, task execution, and autonomous decision-making~\cite{chowa2026language,maddila2026agentic,wang2026survey}. Increasingly, LLM-based applications need to access external data, invoke software tools~\cite{liu2026agents4plc}, and interact with services such as code repositories~\cite{sun2026does} and databases~\cite{kanna2026enabling} to accomplish complex tasks. However, these applications and external services often rely on different interfaces and communication mechanisms~\cite{umer2026systematic}. Traditional integration approaches require developers to implement dedicated connections for individual application--service pairs, resulting in substantial development and maintenance overhead as the number of applications and services grows~\cite{hou2026model}.

To address these challenges, Anthropic introduced the Model Context Protocol (MCP) in November 2024~\cite{anthropic2024mcp}, providing a standardized interface for connecting LLM-based applications with external tools and data sources. MCP follows a host--client--server architecture, in which host applications manage MCP clients that communicate with MCP servers exposing capabilities such as Tools, Resources, and Prompts. Unlike traditional point-to-point integrations, MCP enables different applications to reuse server-provided capabilities through a common protocol, reducing the need for application-specific integration logic and improving interoperability. To support MCP application development, the ecosystem provides official SDKs for languages such as Python, TypeScript, and C\#, as well as higher-level frameworks such as FastMCP. These SDKs and frameworks further simplify development by abstracting protocol messaging, client--server communication, and capability registration.

Although MCP standardizes communication, the challenges of MCP application development extend beyond the protocol itself. Developers using MCP SDKs and frameworks must still implement clients and servers, understand framework APIs and execution mechanisms, configure runtime environments, and integrate with host applications, LLMs, and third-party dependencies. Even when the underlying SDKs function as intended, developers may encounter failures arising from different components of an MCP application. For example, a connection failure may result from an incorrect server configuration, incompatible transport settings, or improper client initialization. Identifying the underlying cause can therefore require developers to examine multiple components and their interactions.

Existing studies have primarily investigated implementation defects within MCP SDKs and frameworks~\cite{he2026understanding} or development and runtime faults reported in MCP server repositories~\cite{oyelayo2026developer,taraghi2026real,owotogbe2026taxonomy}. However, relatively little is known about the problems developers encounter when using MCP SDKs and frameworks to build and integrate applications. In particular, it remains unclear which symptoms developers frequently encounter, what their underlying causes are, and to what extent observable symptoms can help narrow down potential causes. Understanding these relationships can help developers prioritize diagnostic steps and guide framework maintainers in improving API documentation, configuration validation, and error reporting.

In practice, developers often rely on community discussions to diagnose and resolve problems encountered during MCP application development. Providing fix recommendations directly from issue reports could help developers obtain initial troubleshooting guidance while awaiting community responses. However, generating appropriate recommendations presents two challenges for LLMs. First, the same observable symptom may arise from different underlying causes. Focusing on a single explanation may lead an LLM to recommend a fix that does not address the actual problem. Second, the applicability of a fix may depend on framework-specific API conventions, configuration requirements, and version constraints, which may be absent from the issue report~\cite{zimmermann2010makes}. These challenges motivate us to investigate whether LLMs can generate more accurate fix recommendations by considering multiple root cause hypotheses and assessing them against official framework documentation.

To better understand and address these problems, we systematically analyze 485 developer-reported GitHub issues collected from four MCP SDK and framework repositories. We characterize their symptoms and root causes, examine the associations between them and their temporal evolution, and investigate issue discussion and closure characteristics. Building on our empirical findings, we propose \textit{MCPFix}, a training-free, documentation-guided strategy that independently assesses multiple root cause hypotheses and synthesizes fix recommendations. We evaluate \textit{MCPFix} against three baseline strategies using three LLMs on 103 issues with documented solutions. Specifically, we address the following five research questions (RQs):

\noindent\textbf{RQ1: What symptoms do developers encounter when building MCP applications using SDKs and frameworks?} 
We identify seven symptom categories, with Functional Failure, Connection Failure, and Build Failure collectively accounting for 87\% of the issues. No statistically significant differences in symptom distributions are detected across the four frameworks.

\noindent\textbf{RQ2: What are the root causes of developer-reported MCP issues?} 
We identify ten root cause categories. Framework Usage Deviation, Configuration Error, and Server Implementation Error are the most common, collectively accounting for 57\% of the issues. General software engineering factors account for 60\% of the issues, while MCP component-related factors account for 35\%, with the remaining 5\% having unknown root causes. No statistically significant differences in root cause distributions are detected across the four frameworks.

\noindent\textbf{RQ3: How are symptoms associated with root causes, and how do their distributions evolve over time?} 
Symptoms and root causes exhibit a many-to-many relationship. Functional Failure has diverse underlying causes, whereas Build Failure and Connection Failure are associated with more concentrated root cause groups. Configuration Error spans all seven symptom categories. Over time, the proportion of Connection Failure increases in the final two periods, while that of Build Failure generally declines. Regarding root causes, Framework Usage Deviation and Dependency Error account for larger proportions in later periods, while the proportion of Configuration Error generally declines.

\noindent\textbf{RQ4: What are the discussion and closure characteristics of closed developer-reported MCP issues?}  
All four frameworks exhibit a median of three comments per issue. However, closure durations vary substantially, with FastMCP and C\#-SDK exhibiting shorter median durations than Python-SDK and TypeScript-SDK.

\noindent\textbf{RQ5: How effectively can LLMs generate fix recommendations for developer-reported MCP issues?}  
We propose \textit{MCPFix}, a documentation-guided strategy that independently examines multiple root cause hypotheses and synthesizes candidate fixes using official framework documentation. Experiments on 103 issues with GPT-5.4, Gemini-3.5-Flash-Lite, and Qwen3.5-Plus show that access to official documentation improves fix recommendation accuracy, with index-based retrieval yielding further improvements over hyperlink-based navigation. \textit{MCPFix} achieves the highest overall accuracy across all three LLMs, with relative improvements of 52.38\%–67.74\% over direct solution generation.

The main contributions of this study are summarized as follows:
\begin{itemize}
    \item We analyze 485 developer-reported issues from four MCP SDK and framework repositories, constructing taxonomies of seven symptom categories and ten root cause categories and investigating their distributions, associations, temporal evolution, discussion activity, and closure characteristics.

    \item Motivated by the observed diversity of root causes and the prevalence of framework usage and configuration problems, we propose MCPFix, which independently assesses alternative root cause hypotheses against official documentation and synthesizes candidate fixes. 
    
    \item We derive practical implications for developers, framework maintainers, and researchers to improve MCP issue diagnosis, framework usability, and LLM-assisted issue resolution.
\end{itemize}

\section{Background}
\begin{figure*}[th]
    \centering
    \includegraphics[width=\textwidth]{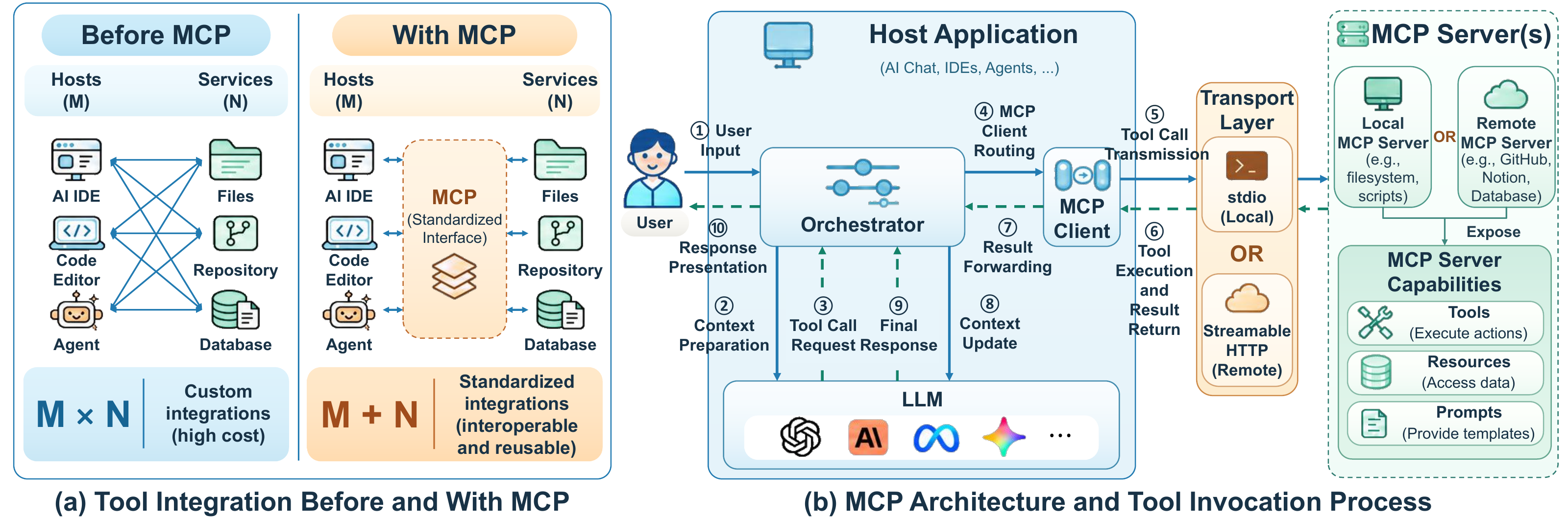}
    \caption{The overview of MCP integration and interaction.}
    \label{fig:mcp_overview}
\end{figure*}

Figure~\ref{fig:mcp_overview}(a) illustrates how MCP simplifies tool integration. In traditional approaches, connecting $M$ applications to $N$ external services may require up to $M \times N$ dedicated integrations, resulting in substantial development and maintenance overhead.  
By introducing a standardized protocol layer, MCP enables applications to reuse server-provided capabilities, potentially reducing the number of distinct integration implementations from $M \times N$ toward $M+N$ and improving interoperability and reusability.

MCP follows a host--client--server architecture comprising three core components, as illustrated in Figure~\ref{fig:mcp_overview}(b). The \textit{Host}, such as an AI chat application, IDE, or agent, coordinates LLM interactions and manages MCP clients. Each \textit{MCP Client} maintains a connection with a corresponding \textit{MCP Server}, handling capability discovery, request transmission, and result reception. MCP servers expose external functionalities through three standardized primitives: \textit{Tools} for executing operations, \textit{Resources} for accessing data, and \textit{Prompts} for providing reusable interaction templates. MCP servers can be deployed locally or remotely, typically using \textit{stdio} for local processes or \textit{Streamable HTTP} for remote communication. As indicated by ``OR'' in Figure~\ref{fig:mcp_overview}(b), these represent alternative deployment and transport configurations rather than sequential stages of a single interaction.

Figure~\ref{fig:mcp_overview}(b) further illustrates a typical tool invocation process in an MCP-enabled agent system. Capability discovery may occur during connection initialization or subsequent capability updates, rather than being repeated for every user request. The following steps describe how the discovered capabilities are used during a typical interaction:

(1) \textbf{User Input:} The user issues a natural-language request to the host application.

(2) \textbf{Context Preparation:} The orchestrator prepares the user request and available MCP capabilities, previously discovered through the MCP client, as context for the LLM.

(3) \textbf{Tool Call Request:} The LLM analyzes the prepared context, determines whether external tools are required, and, if necessary, generates a structured tool call request specifying the target tool and its parameters.

(4) \textbf{MCP Client Routing:} The orchestrator routes the tool call request to the corresponding MCP client.

(5) \textbf{Tool Call Transmission:} The MCP client transmits the tool call request to the target MCP server through the selected transport mechanism.

(6) \textbf{Tool Execution and Result Return:} The MCP server executes the requested tool and returns the execution result to the MCP client.

(7) \textbf{Result Forwarding:} The MCP client forwards the execution result to the orchestrator.

(8) \textbf{Context Update:} The orchestrator incorporates the tool execution result into the interaction context and provides the updated information to the LLM.

(9) \textbf{Final Response:} The LLM generates a response based on the user request and the tool execution result.

(10) \textbf{Response Presentation:} The orchestrator presents the generated response to the user through the host application.

Through this interaction mechanism, MCP decouples external capability implementations from AI application logic, enabling LLM-based agents to interact with diverse external systems through standardized protocol primitives. In practice, developers typically rely on MCP SDKs and development frameworks to implement MCP servers and clients without manually handling low-level protocol details.

However, while these SDKs and frameworks simplify MCP development, developers still encounter challenges when building and integrating MCP-based systems. Such challenges may arise from implementing tools, resources, and client--server interactions, configuring runtime environments, managing dependencies, understanding framework APIs, and integrating with host applications, LLMs, and third-party services. Investigating their symptoms and root causes can help identify common development problems, while examining their associations and temporal evolution can provide insights into fault diagnosis and changing development challenges. Furthermore, analyzing issue discussions and closure characteristics can reveal how these problems are handled by the community and motivate the exploration of LLM-assisted fix recommendation generation.

\section{Methodology}
\subsection{Data Collection}

\noindent \textbf{Data Source Selection.}
Following previous studies~\cite{islam2019comprehensive,zhang2018empirical,song2026investigating}, we initially consider GitHub and Stack Overflow as potential data sources for investigating problems encountered during MCP development. 
Since MCP was introduced in November 2024~\cite{anthropic2024mcp}, we restrict our data collection to the period from November 2024 to  December 1, 2026. For Stack Overflow, we search for posts containing the keyword `MCP' within this period, obtaining 391 posts. Following previous studies~\cite{wang2023compatibility,cao2022understanding}, we further retain only questions with accepted answers to identify cases with documented solutions, resulting in 43 posts. Given the limited number of eligible posts, we ultimately select GitHub Issues as the sole data source for our empirical analysis.

To identify candidate repositories, we consider the official MCP SDKs maintained by the Model Context Protocol open-source project across multiple programming languages, as well as three community-developed projects: FastMCP (Python, originally developed by jlowin), FastMCP (TypeScript, developed by punkpeye), and mcp-go (Go, developed by mark3labs).

\begin{figure*}[tb]
    \centering
    \includegraphics[width=\linewidth]{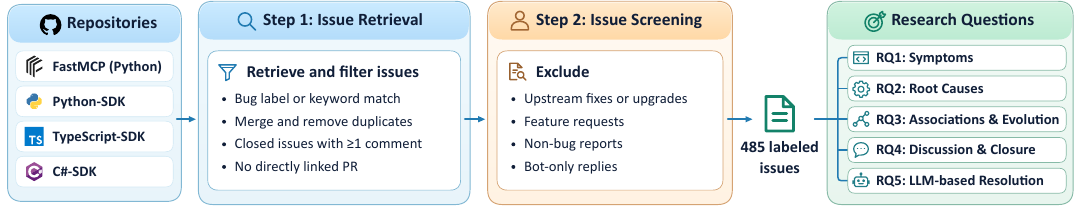}
    \captionsetup{skip=3pt}
    \caption{The issue collection and screening process.}
    \label{fig:collection}
\end{figure*}

As illustrated in Figure ~\ref{fig:collection}, the issue collection and screening process consists of two stages: issue retrieval and manual screening. In the first stage, we retrieve bug-related GitHub issues using two complementary search strategies. First, we collect issues labeled `bug'. Second, following previous studies~\cite{zhang2018empirical,yang2022comprehensive}, we search for issues containing commonly used bug-related keywords, including `fix', `error', `problem', `bug', `fault', `fail', `exception', `crash', `traceback', `wrong', and `invalid'. Finally, we merge the results and remove duplicate issues.

To focus on problems encountered by developers when using MCP SDKs and frameworks to build and integrate MCP applications, rather than bugs within the SDKs and frameworks themselves, we retain only closed issues with at least one comment and exclude those directly linked to pull requests. Closed issues with discussion threads are more likely to provide sufficient diagnostic evidence, such as problem clarification, troubleshooting attempts, and explanations of the underlying causes, thereby facilitating root cause identification. Excluding issues directly linked to pull requests helps reduce the inclusion of framework-internal defects addressed through upstream code changes. We further identify such defects without explicit PR links through manual screening.  Table~\ref{tab:issue_count} summarizes the number of candidate issues across the investigated repositories. Based on these results, we select repositories containing at least 200 candidate issues to obtain sufficiently large candidate pools for manual screening and subsequent cross-framework comparisons. As shown in Table~\ref{tab:issue_count}, the four selected repositories contain between 257 and 653 candidate issues each, whereas the next largest repository contains 139. The threshold therefore falls within an observable gap in the candidate issue counts and concentrates our analysis on repositories with comparatively extensive issue histories. These frameworks have also been identified as widely adopted in MCP application development by He et al.~\cite{he2026understanding}.

\noindent\textbf{Dataset Construction.}
In the second stage, two authors independently conduct manual screening of the candidate issues by examining their descriptions and available discussions. We exclude issues that meet any of the following criteria:

\begin{itemize}
    \item Issues confirmed to be resolved through upstream pull requests or framework version upgrades that address framework-internal defects.
    \item Feature requests or enhancement proposals.
    \item Issues unrelated to software bugs, such as repository management or testing issues.
    \item Issues containing only automated bot responses.
\end{itemize}

For example, C\#-SDK Issue \#512~\cite{csharp-sdk-512} is excluded because it was resolved by PR \#501~\cite{csharp-sdk-pr-501} despite the absence of a direct GitHub link between the issue and the pull request. FastMCP Issue \#2482~\cite{fastmcp-2482} is excluded because it requests a new adapter rather than reporting an existing problem. FastMCP Issue \#1957~\cite{fastmcp-1957} was created to test the Marvin bot, while FastMCP Issue \#2467~\cite{fastmcp-2467} contains only bot-generated replies and was automatically closed.

Disagreements between the two authors are resolved through discussion with a third author until consensus is reached. We assess inter-rater agreement using Cohen's kappa, obtaining a value of 0.82, indicating strong agreement. 
The four selected repositories initially contribute 1,747 candidate issues. After manual screening, we retain 485 issues (27.8\%), including 199 from FastMCP, 112 from Python-SDK, 97 from TypeScript-SDK, and 77 from C\#-SDK.

\begin{table}[t]
\centering
\caption{The distribution of candidate issues across MCP SDKs and frameworks.}
\label{tab:issue_count}
\begin{tabular}{lr|lr}
\toprule
\textbf{Framework} & \textbf{Count} &
\textbf{Framework} & \textbf{Count} \\
\midrule
FastMCP (Python)     & 653 &
mcp-go               & 85  \\

Python-SDK           & 503 &
Kotlin-SDK           & 55 \\

TypeScript-SDK       & 334 &
FastMCP (TypeScript) & 48 \\

C\#-SDK              & 257 &
PHP-SDK              & 40 \\

Java-SDK             & 139 &
Swift-SDK            & 17 \\

Go-SDK               & 135&
Ruby-SDK             & 12 \\

Rust-SDK             & 120 &
                     &    \\
\bottomrule
\end{tabular}
\end{table}

\subsection{Taxonomy Construction and Annotation}

We annotate each issue along two complementary dimensions: bug symptom and root cause. All three authors involved in the annotation process have one to two years of experience in MCP application development. We develop the taxonomies through a pilot annotation of 40\% of the dataset, followed by four rounds of iterative refinement and validation on the remaining 60\%.

\noindent \textbf{Pilot Annotation.}
Two authors independently perform open coding on a randomly selected 40\% of the dataset to identify bug symptoms and root causes. They examine each issue's description and discussion and observe that most issues have a clearly identifiable primary symptom and root cause. Based on this observation, we adopt a single-label scheme for each dimension. When multiple potential causes are discussed, we select the one best supported by the available evidence. If the underlying cause cannot be determined due to insufficient information, we assign the issue to the Unknown category. 

The authors then group semantically similar labels into categories and subcategories to construct hierarchical taxonomies through a bottom-up approach. Disagreements are resolved through discussion with a third author until consensus is reached. Subsequently, all three authors jointly review the proposed taxonomies and refine their category definitions, label mappings, and hierarchical relationships.

\noindent \textbf{Iterative Taxonomy Refinement and Validation.}
The two authors independently annotate the remaining 60\% of the dataset in four rounds, each covering approximately 25\% of the remaining issues. Issues that cannot be classified using the existing categories despite sufficient diagnostic evidence are temporarily labeled as Undecided. Unlike Unknown, which denotes an unidentified root cause due to insufficient information, Undecided indicates that the existing taxonomy may require refinement.

After each round, inter-rater agreement is assessed before disagreements are resolved with the assistance of a third author. The authors then review Undecided cases to refine existing categories or introduce new ones as needed. To maintain consistency across rounds, previously annotated issues affected by taxonomy revisions are reexamined, and Undecided issues are reassigned according to the updated taxonomy. 
Several new symptom and root cause categories emerge during this iterative process. In the final round, Cohen's kappa, calculated from the two authors' independent annotations before consensus resolution, reaches 0.89 for symptoms and 0.81 for root causes, indicating substantial agreement. No new categories emerge in this round, suggesting that the taxonomies have stabilized within the analyzed dataset.

\section{Results}
\subsection{RQ1: Symptom Analysis}
\subsubsection{\textbf{Symptom Taxonomy}} We identify seven symptom categories through manual analysis of the collected issues. The definition of each category is presented below.

(a) \textit{\textbf{Functional Failure}.}
This symptom refers to cases where an application runs without crashing but produces unexpected behavior or incorrect results. For example, in FastMCP Issue \#2044~\cite{fastmcp-2044}, a tool is successfully invoked using the Qwen3:8B model, whereas the same input fails to invoke the tool correctly with Qwen3:1.7B.

(b) \textit{\textbf{Connection Failure}.}
This symptom refers to failures occurring when a client attempts to communicate with a server, such as being unable to establish a connection or invoke tools or resources exposed by the server. For example, in Python-SDK Issue \#940~\cite{python-sdk-940}, the client reports a connection failure after sending a request to a streamable server.

(c) \textit{\textbf{Build Failure}.}
This symptom refers to errors during installation, compilation, initialization, or startup that prevent an application from entering normal execution. For example, in Python-SDK Issue \#1101~\cite{python-sdk-1101}, an import error is raised when executing the client script.

(d) \textit{\textbf{Crash}.}
This symptom refers to unexpected program termination during execution accompanied by an error message. For example, in FastMCP Issue \#2138~\cite{fastmcp-2138}, the program crashes with a segmentation fault when executed in a compiled environment.

(e) \textit{\textbf{Hang}.}
This symptom refers to situations where the program remains running indefinitely and fails to terminate or make further progress as expected. For example, in FastMCP Issue \#320~\cite{fastmcp-320}, the program hangs because an extra parameter is mistakenly provided.

(f) \textit{\textbf{Performance Issue}.}
This symptom refers to cases where the program functions correctly but exhibits significantly higher execution time or memory consumption than expected. For example, in FastMCP Issue \#1583~\cite{fastmcp-1583}, tool response latency is substantially longer than anticipated.

(g) \textit{\textbf{Multi-instance Failures}.}
This symptom refers to errors that occur when the same MCP service is deployed with multiple replicas or worker processes. For example, in FastMCP Issue \#1640~\cite{fastmcp-1640}, the service functions correctly with a single replica but encounters request errors when scaled to two replicas.

\subsubsection{\textbf{Symptom Distribution}}

\begin{figure}[tb]
    \centering
      \includegraphics[width=1\linewidth]{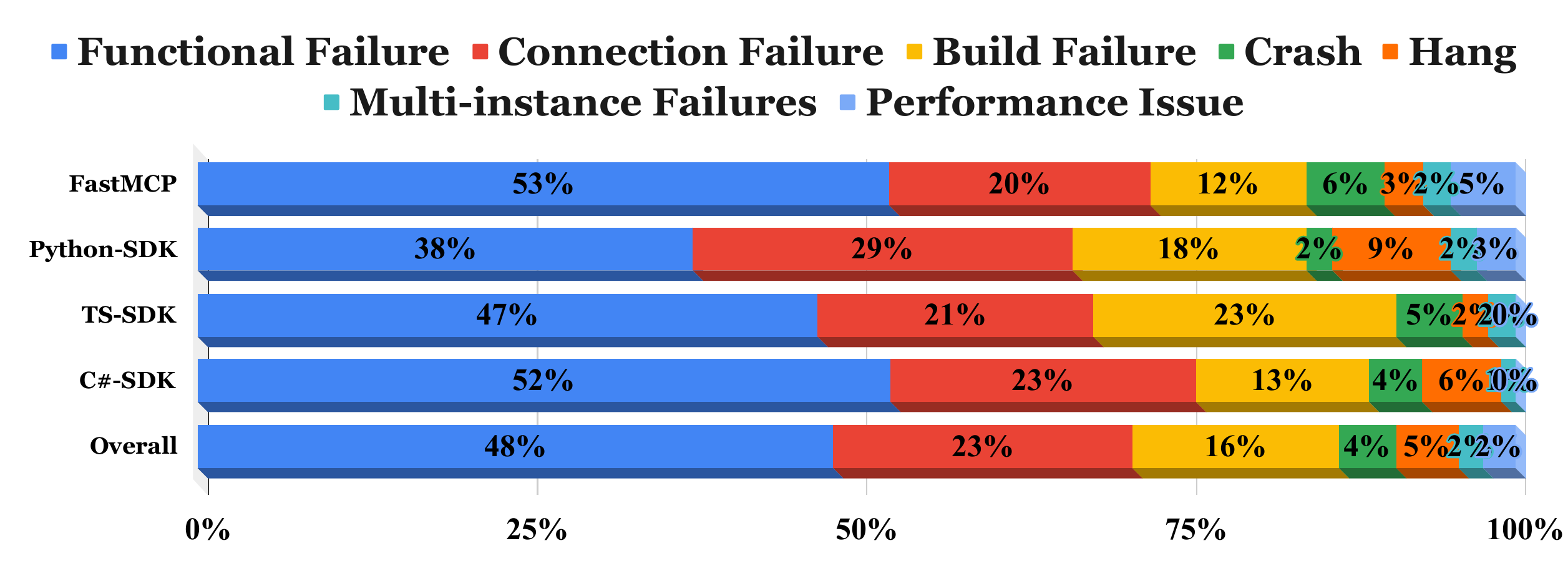}
      \captionsetup{skip=3pt}
      \caption{The distribution of symptoms.}
      \label{fig:symptom}
\end{figure}

Figure~\ref{fig:symptom} presents the distribution of the seven symptom categories across the four MCP frameworks. Overall, \textit{Functional Failure} is the most prevalent symptom, accounting for 48\% of all issues, followed by \textit{Connection Failure} (23\%) and \textit{Build Failure} (16\%). Together, these three categories account for 87\% of the collected issues, while the remaining four categories---\textit{Crash}, \textit{Hang}, \textit{Performance Issue}, and \textit{Multi-instance Failures}---collectively account for only 13\%. Across individual frameworks, \textit{Functional Failure} remains the most common symptom, ranging from 38\% in Python-SDK to 53\% in FastMCP.


To examine whether symptom distributions differ significantly across frameworks, we perform statistical analysis on the 485 issues.
Given the small frequencies in some symptom categories, we employ the Fisher--Freeman--Halton (FFH) test~\cite{mehta1983network}, following the group comparison approach of Bavota et al.~\cite{bavota2012does}. We conduct an overall comparison and six pairwise comparisons, applying Holm--Bonferroni correction~\cite{holm1979simple} at a significance level of 0.05. We also calculate Cram\'er's $V$~\cite{cohen2013statistical} to quantify the strength of association between frameworks and symptom categories, with larger values indicating stronger associations.

The statistical test results are summarized in Table~\ref{tab:framework_comparison}. The overall test reveals no statistically significant difference in symptom distributions among the four frameworks (adjusted $p = 0.0599$), with a relatively small overall effect size (Cram\'er's $V = 0.145$). Similarly, none of the six pairwise comparisons reaches statistical significance after correction, with the smallest adjusted $p$-value of 0.0644 observed between FastMCP and Python-SDK. Pairwise Cram\'er's $V$ values range from 0.148 to 0.240, indicating relatively weak to modest associations. Thus, although symptom proportions vary across frameworks, the observed associations are generally limited, and no statistically significant distributional differences are detected.

\begin{findingbox}
\textbf{Finding 1.}
Functional Failure, Connection Failure, and Build Failure are the three dominant symptoms, collectively accounting for 87\% of developer-reported issues. Despite variations in their proportions, no statistically significant differences in symptom distributions are detected across the four MCP frameworks.
\end{findingbox}

\begin{table}[t]
\centering
\caption{The FFH test results and Cram\'er's $V$ across MCP frameworks.}
\label{tab:framework_comparison}
\footnotesize
\setlength{\tabcolsep}{4pt}
\renewcommand{\arraystretch}{1.1}

\begin{tabular}{lcc}
\toprule
\textbf{Comparison} & \textbf{Adjusted $p$} & \textbf{Cram\'er's $V$} \\
\midrule
\multicolumn{3}{l}{\textit{Symptoms}} \\
\midrule
Overall                        & 0.0599 & 0.145 \\
FastMCP vs. Python-SDK         & 0.0644 & 0.230 \\
Python-SDK vs. TypeScript-SDK  & 0.2602 & 0.240 \\
FastMCP vs. TypeScript-SDK     & 0.4455 & 0.182 \\
C\#-SDK vs. Python-SDK         & 1.0000 & 0.189 \\
C\#-SDK vs. TypeScript-SDK     & 1.0000 & 0.168 \\
C\#-SDK vs. FastMCP            & 1.0000 & 0.148 \\
\midrule
\multicolumn{3}{l}{\textit{Root Causes}} \\
\midrule
Overall                        & 0.0599 & 0.160 \\
C\#-SDK vs. TypeScript-SDK     & 0.1218 & 0.327 \\
Python-SDK vs. TypeScript-SDK  & 0.1691 & 0.283 \\
FastMCP vs. Python-SDK         & 0.6247 & 0.192 \\
FastMCP vs. TypeScript-SDK     & 0.1218 & 0.250 \\
C\#-SDK vs. FastMCP            & 1.0000 & 0.143 \\
C\#-SDK vs. Python-SDK         & 1.0000 & 0.183 \\
\bottomrule
\end{tabular}
\end{table}

\subsection{RQ2: Root Cause Analysis}
\subsubsection{\textbf{Root Cause Taxonomy}}
In this study, we analyze 485 valid issues and classify their root causes into ten categories. The first five categories concern MCP components and their interactions. The next four categories represent common software engineering problems that are also frequently observed in traditional software systems and deep learning frameworks. 

(a) \textit{\textbf{Server Implementation Error}.}
This category refers to implementation defects in MCP server code that are responsible for realizing the MCP protocol. These defects originate from incorrect logic or faulty implementations on the server side. Specifically, this category consists of the following subcategories: (a) \textit{\textbf{Server Implementation Error}}, such as C\#-SDK Issue \#1072~\cite{csharp-sdk-1072}, where the server violates the protocol specification, causing the client's \texttt{ListToolsAsync()} method to enter an infinite loop; (b) \textit{\textbf{Tool Implementation Error}}, such as TypeScript-SDK Issue \#244~\cite{typescript-sdk-244}, where \texttt{console.log} statements in server code, including a tool handler, write non-protocol text to standard output and cause JSON parsing failures; directing the logs to standard error prevents the failure; (c) \textit{\textbf{Resource Implementation Error}}, such as FastMCP Issue \#407~\cite{fastmcp-407}, where mixing the low-level Resource class with FastMCP's Resource causes the subsequent \texttt{list\_resources()} call to fail.

(b) \textit{\textbf{Client Implementation Error}.}
This category refers to implementation defects in MCP client code. These issues are caused by incorrect client-side logic rather than server-side behavior. For example, in Python-SDK Issue \#940~\cite{python-sdk-940}, the client fails to establish a connection with the server because incorrect parameters are passed during client implementation.

(c) \textit{\textbf{Transport Error}.}
MCP supports multiple transport mechanisms for different deployment scenarios. This category refers to failures caused by selecting or implementing an inappropriate transport method for communication between the client and server. For example, in C\#-SDK Issue \#492~\cite{csharp-sdk-492}, the server should use Streamable HTTP or SSE to correctly implement data communication.

(d) \textit{\textbf{Third-Party Application Error}.}
MCP applications are typically integrated with third-party applications such as Visual Studio Code, Windsurf, and Claude Code. This category refers to defects originating from these external applications rather than from the MCP framework itself. For example, in TypeScript-SDK Issue \#800~\cite{typescript-sdk-800}, an issue in Windsurf causes multiple MCP applications to malfunction, and the problem is resolved after Windsurf fixes the underlying defect.

(e) \textit{\textbf{LLM Error}.}
This category refers to failures associated with incorrect or unexpected LLM behavior during MCP interactions. For example, in C\#-SDK Issue \#674~\cite{csharp-sdk-674}, using Nvidia Nemotron LLM to invoke a multi-parameter tool in streaming mode results in a missing required parameter, whereas non-streaming invocation succeeds. The reporter confirms that switching to DeepSeek resolves the issue.

(f) \textit{\textbf{Dependency Error}.}
This category covers issues arising from dependency defects, incorrect imports of SDK or library components, and incompatible dependency versions. Specifically, this category consists of the following subcategories: (a) \textit{\textbf{Third-Party Dependency Error}}, such as FastMCP Issue \#2313~\cite{fastmcp-2313}, where a bug in the \texttt{beartype} library causes application startup failure and is subsequently fixed in \texttt{beartype} version 0.22.5; (b) \textit{\textbf{Incorrect Dependency Import}}, such as FastMCP Issue \#816~\cite{fastmcp-816}, where the \texttt{Image} class is imported from \texttt{mcp.server.fastmcp} instead of \texttt{fastmcp}, causing images to be incorrectly converted into strings; (c) \textit{\textbf{Dependency Version Error}}, such as FastMCP Issue \#2968~\cite{fastmcp-2968}, where, in the reported environment, Google ADK pins \texttt{opentelemetry-sdk} to version 1.37.0 while a transitive dependency of FastMCP requires a version in the 1.39 series; relaxing the upstream constraint allows the original installation command to succeed in a fresh environment.

(g) \textit{\textbf{Configuration Error}.}
This category refers to issues caused by incorrect software or environment configurations. Specifically, this category consists of the following subcategories: (a) \textit{\textbf{Environment Configuration Error}}, such as Python-SDK Issue \#803~\cite{python-sdk-803}, where an outdated Python version prevents the MCP package from being installed; (b) \textit{\textbf{Configuration File Error}}, such as Python-SDK Issue \#1082~\cite{python-sdk-1082}, where a Claude Desktop configuration entry lacks the required \texttt{command} field, preventing the application from launching; removing the invalid entry resolves the problem; (c) \textit{\textbf{Code Configuration Error}}, such as FastMCP Issue \#320~\cite{fastmcp-320}, where an unnecessary \texttt{-y} argument is added to \texttt{NpxStdioTransport}, causing the application to hang.

(h) \textit{\textbf{Version Error}.}
This category refers to issues caused by using an incompatible or outdated version of the MCP framework itself. For example, in Python-SDK Issue \#813~\cite{python-sdk-813}, an obsolete MCP version causes the application to hang during execution.

(i) \textit{\textbf{Framework Usage Deviation}.} 
This category refers to issues caused by discrepancies between developers' understanding or usage of the MCP framework and its intended design. Issues caused by incorrect configurations, dependency problems, or framework version problems are classified into their respective categories rather than Framework Usage Deviation. Specifically, this category consists of the following subcategories: (a) \textit{\textbf{Design Misunderstanding}}, such as FastMCP Issue \#1115~\cite{fastmcp-1115}, where the developer expects the lifespan function to execute only when the server starts and stops, whereas the lifespan runs once per client session rather than once per server process; (b) \textit{\textbf{Incorrect Framework Usage}}, such as C\#-SDK Issue \#646~\cite{csharp-sdk-646}, where the developer omits the call to \texttt{await builder.Build().RunAsync()}, causing the server to terminate immediately after startup.

(j) \textit{\textbf{Unknown}.}
This category includes issues whose root causes cannot be confidently determined because the available information in the issue reports and subsequent discussions is insufficient.

\subsubsection{\textbf{Root Cause Distribution}}

\begin{figure}[tb]
    \centering
      \includegraphics[width=1\linewidth]{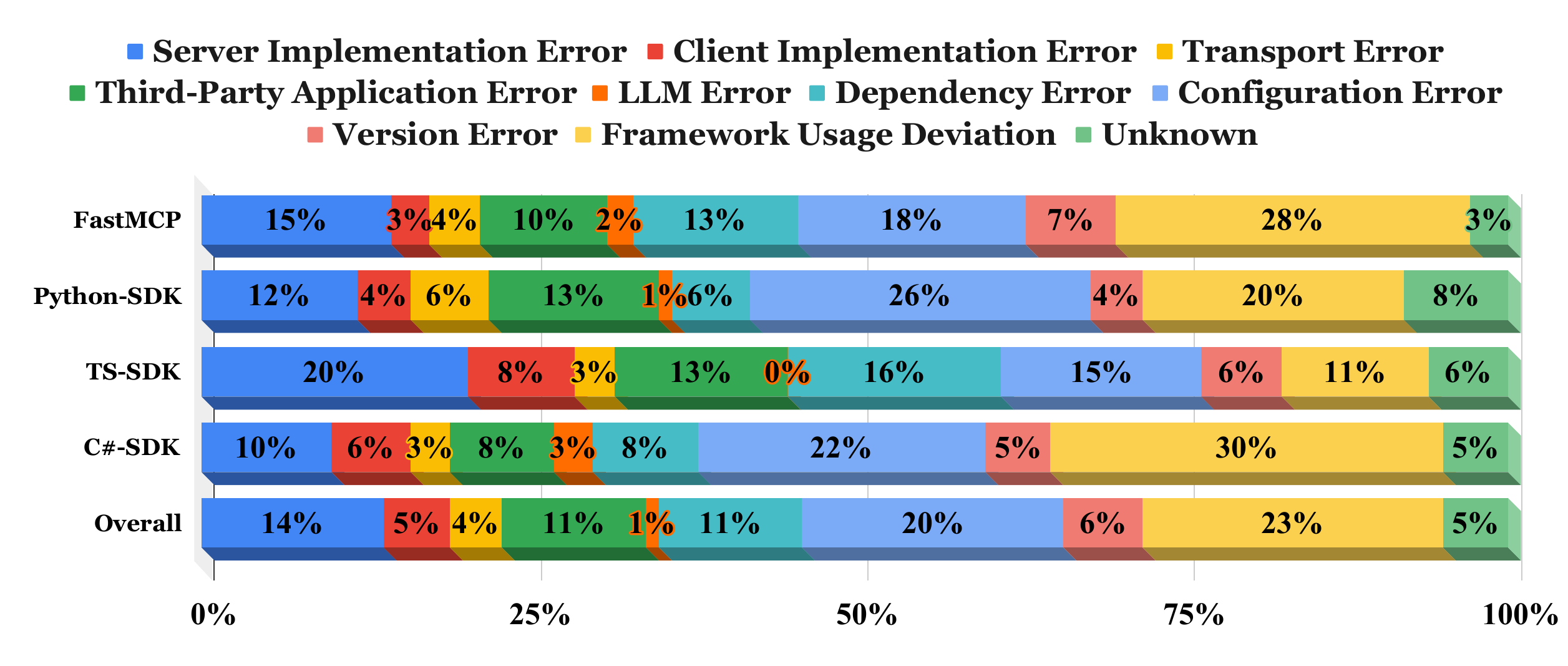}
      \captionsetup{skip=3pt}
      \caption{The distribution of root causes.}
      \label{fig:root_cause}
\end{figure}

Figure~\ref{fig:root_cause} presents the distribution of root causes across the 485 issues collected from four MCP frameworks. Overall, \textit{Framework Usage Deviation} is the most prevalent root cause, accounting for 111 issues (23\%), followed by \textit{Configuration Error} with 97 issues (20\%) and \textit{Server Implementation Error} with 69 issues (14\%). Together, these three categories account for 57\% of all issues. \textit{Dependency Error} (11\%) and \textit{Third-Party Application Error} (11\%) are also common, bringing the cumulative proportion of the top five categories to 79\%. The remaining categories occur less frequently, including 25 issues (5\%) classified as \textit{Unknown} due to insufficient diagnostic information.

To further characterize these root causes, we distinguish between general software engineering factors and MCP component-related factors based on the primary focus of each category. General software engineering factors correspond to problems commonly encountered across software frameworks, including \textit{Framework Usage Deviation}, \textit{Configuration Error}, \textit{Dependency Error}, and \textit{Version Error}. These factors account for 290 issues (60\%). MCP component-related factors concern the implementation or behavior of components involved in MCP interactions, including \textit{Server Implementation Error}, \textit{Client Implementation Error}, \textit{Transport Error}, \textit{Third-Party Application Error}, and \textit{LLM Error}. These factors account for 170 issues (35\%). The remaining 25 issues (5\%) have unknown root causes.

To examine whether root cause distributions differ significantly across MCP frameworks, we apply the same FFH test~\cite{mehta1983network}, Holm--Bonferroni correction, and Cram\'er's $V$ used in the symptom analysis. We exclude 25 issues classified as \textit{Unknown}, leaving 460 issues for statistical testing. 
Table~\ref{tab:framework_comparison} shows no statistically significant difference in the overall root cause distributions across the four frameworks (adjusted $p = 0.0599$), with a relatively small overall effect size (Cram\'er's $V = 0.160$). Similarly, none of the six pairwise comparisons reaches statistical significance after correction. The smallest adjusted $p$-value of 0.1218 is observed in both the FastMCP vs.\ TypeScript-SDK and C\#-SDK vs.\ TypeScript-SDK comparisons. Pairwise Cram\'er's $V$ values range from 0.143 to 0.327, indicating varying strengths of association, with some comparisons exhibiting moderate effects. Thus, although root cause proportions vary across frameworks, no statistically significant distributional differences are detected.

\begin{findingbox}
\textbf{Finding 2.}
Framework Usage Deviation, Configuration Error, and Server Implementation Error are the three most prevalent root causes, collectively accounting for 57\% of issues. General software engineering factors account for 60\%, while MCP component-related factors account for 35\%. No statistically significant differences in root cause distributions are detected across the four MCP frameworks.
\end{findingbox}

\subsection{RQ3: Symptom--Root Cause Associations and Temporal Evolution}

\subsubsection{\textbf{Symptom--Root Cause Associations}}

\begin{figure}[tb]
    \centering
    \includegraphics[width=1\linewidth]{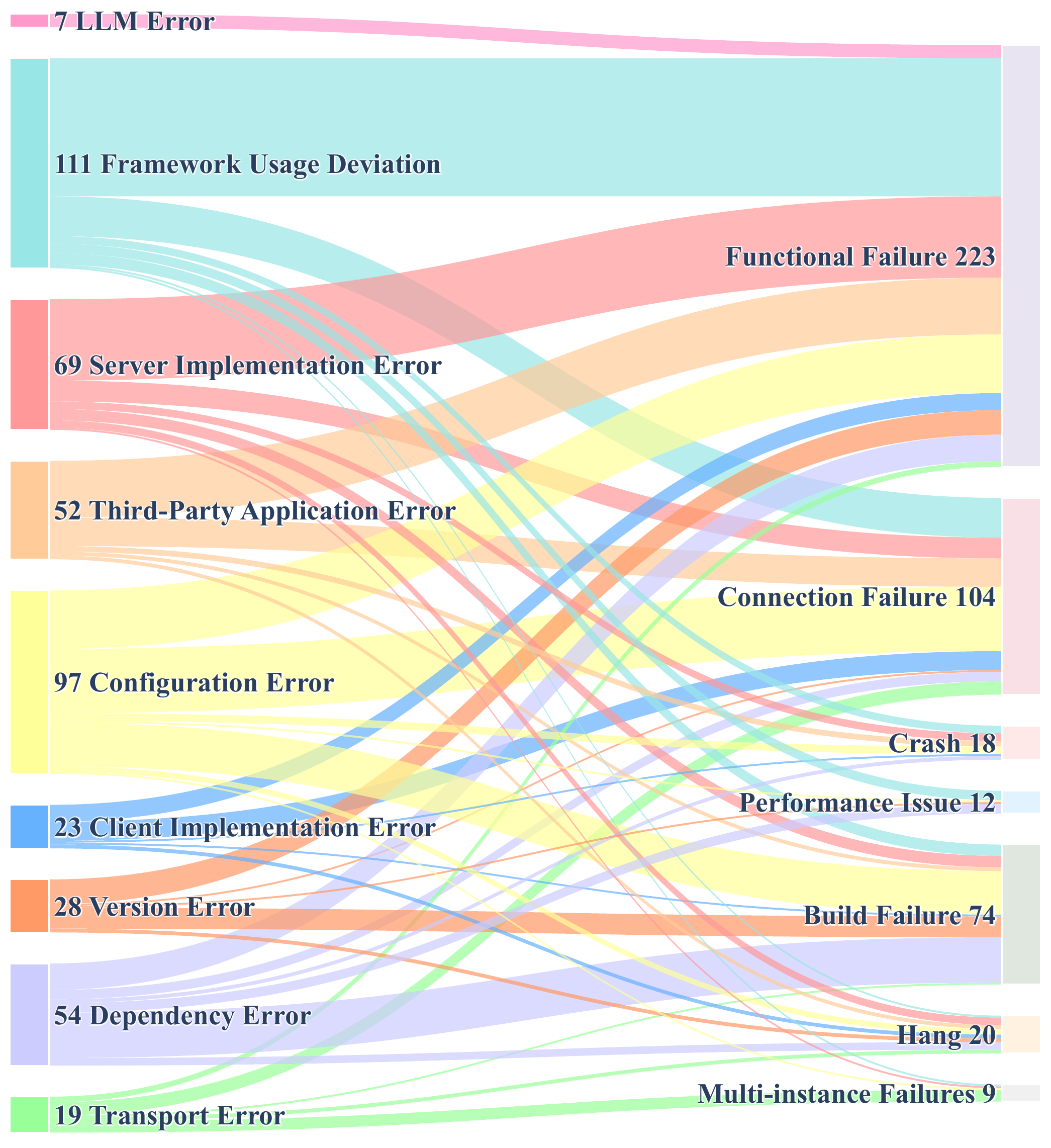}
    \captionsetup{skip=3pt}
    \caption{The mapping between symptoms and root causes.}
    \label{fig:symptom_root}
\end{figure}

To investigate the relationships between symptoms and root causes, we exclude 25 issues with \textit{Unknown} root causes and analyze the remaining 460 issues, as illustrated in Figure~\ref{fig:symptom_root}. We further conduct an exploratory analysis by comparing the prevalence of selected high-frequency root cause categories among issues exhibiting a particular symptom with their prevalence among issues exhibiting other symptoms. Overall, symptoms and root causes exhibit a many-to-many relationship.

\textit{Functional Failure} is associated with all nine identified root cause categories. Among its 223 occurrences, \textit{Framework Usage Deviation} (73, 32.7\%) and \textit{Server Implementation Error} (43, 19.3\%) are the two leading causes. Together, they account for 52.0\% (116/223) of \textit{Functional Failure} issues, compared with 27.0\% (64/237) of issues exhibiting other symptoms. The remaining 48.0\% are distributed across seven other root cause categories, suggesting that \textit{Functional Failure} alone provides limited guidance for identifying a specific root cause.

For \textit{Build Failure}, dependency, version, and configuration errors collectively account for 78.4\% (58/74) of issues, compared with 31.3\% (121/386) of issues exhibiting other symptoms. These three causes are therefore approximately 2.5 times as prevalent among \textit{Build Failure} issues as among issues exhibiting other symptoms. This suggests that developers encountering build failures may benefit from prioritizing dependency, version, and configuration checks. For \textit{Connection Failure}, configuration errors, framework usage deviations, and third-party application errors collectively account for 67.3\% (70/104) of issues, compared with 53.4\% (190/356) of issues exhibiting other symptoms. The smaller difference indicates that these three causes are also relatively common across other symptom categories.

From the root cause perspective, \textit{Framework Usage Deviation} and \textit{Configuration Error} exhibit the broadest symptom coverage, as both are associated with all seven symptom categories. However, their symptom distributions differ. \textit{Functional Failure} accounts for 65.8\% (73/111) of issues attributed to \textit{Framework Usage Deviation}, compared with 32.0\% (31/97) of those attributed to \textit{Configuration Error}. The latter manifests primarily as \textit{Connection Failure} (34), \textit{Functional Failure} (31), and \textit{Build Failure} (23), collectively accounting for 90.7\% (88/97) of configuration-related issues.

These observations suggest that symptoms vary in their diagnostic value. While some symptoms help narrow down potential root causes, identifying the underlying problem may still require examining multiple plausible root cause hypotheses.

\begin{findingbox}
\textbf{Finding 3.}
Symptoms and root causes exhibit a many-to-many relationship, with symptoms providing varying levels of diagnostic guidance. Dependency, version, and configuration errors account for 78.4\% of \textit{Build Failure} issues, compared with 31.3\% of issues exhibiting other symptoms. \textit{Functional Failure} is associated with all nine identified root cause categories, while both \textit{Framework Usage Deviation} and \textit{Configuration Error} span all seven symptom categories.
\end{findingbox}

\begin{figure}[tb]
    \centering
      \includegraphics[width=1\linewidth]{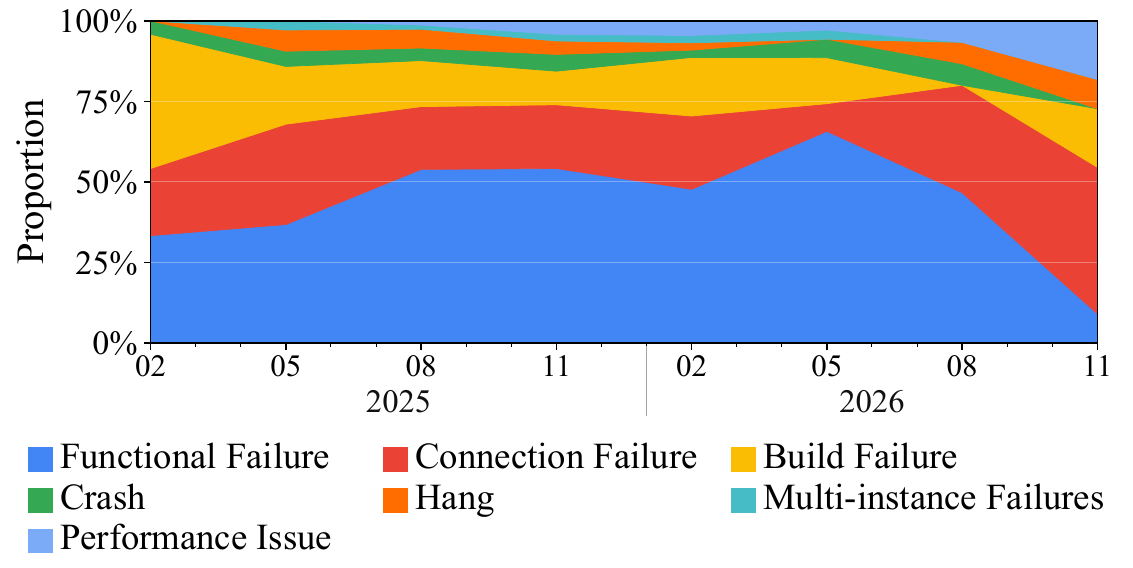}
      \captionsetup{skip=3pt}
      \caption{The distribution of symptoms by time period.}
      \label{fig:symptom_time}
\end{figure}

\begin{figure}[tb]
    \centering
      \includegraphics[width=1\linewidth]{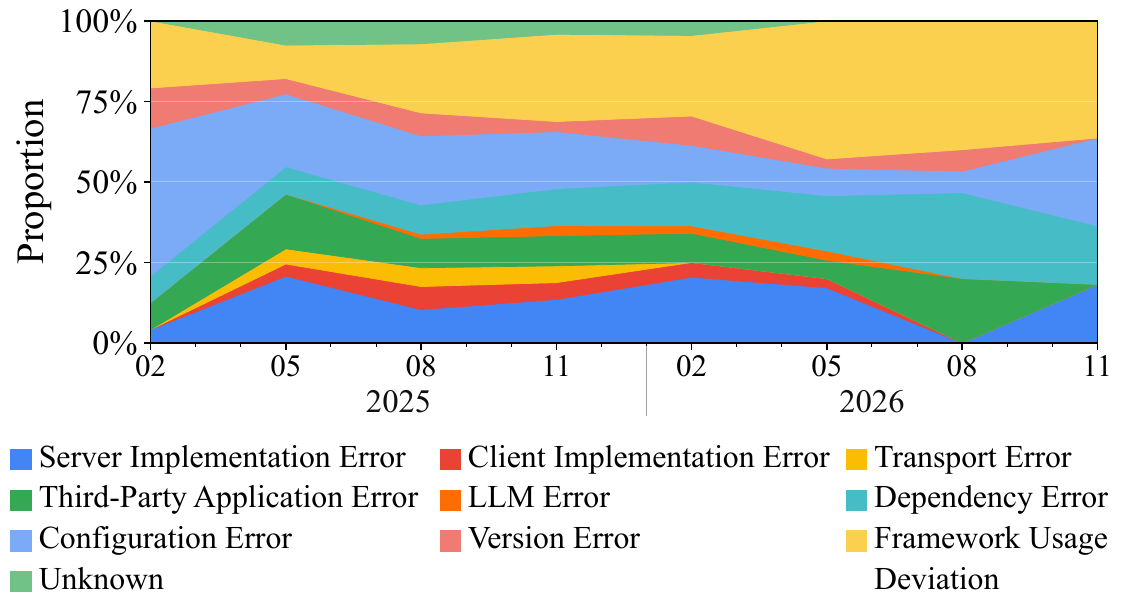}
      \captionsetup{skip=3pt}
      \caption{The distribution of root causes by time period.}
      \label{fig:rootcause_time}
\end{figure}

\subsubsection{\textbf{Temporal Evolution of Symptoms and Root Causes}}

We group issues by their creation dates into three-month periods starting in November 2024, with the final period extended through December 1, 2026.

Figure~\ref{fig:symptom_time} illustrates the temporal evolution of symptom distributions. The proportion of \textit{Functional Failure} fluctuates over time, reaching its highest level in February--April 2026 before declining in the following two periods. \textit{Build Failure} accounts for a relatively large proportion in the early period but generally decreases thereafter. In contrast, \textit{Connection Failure} increases substantially after April 2026 and becomes the most prevalent symptom in the final period. One possible explanation is that early development problems are more closely related to installation, environment setup, and application startup, whereas communication and session management challenges become more prominent as MCP-based applications evolve.

Figure~\ref{fig:rootcause_time} illustrates the temporal evolution of root cause distributions. \textit{Configuration Error} accounts for a relatively large proportion in the early period but generally declines thereafter. The proportion of \textit{Framework Usage Deviation} rises from 25.0\% to a peak of 42.9\% in February--April 2026 before declining to 36.4\% in the final period. Meanwhile, although \textit{Dependency Error} declines in the final period, its proportion is generally higher in later periods than in earlier ones.

These trends may reflect shifts in the challenges encountered during MCP application development. The decline in \textit{Configuration Error} may be associated with developers becoming more familiar with MCP deployment and configuration practices. The increase in \textit{Framework Usage Deviation} may be related to difficulties in understanding increasingly complex framework abstractions and interaction mechanisms. For example, in C\#-SDK Issue \#1518~\cite{csharp-sdk-1518} from April 2026, the developer expected the client to stop sending GET requests for receiving server-initiated messages when the server operated in stateless mode. However, the maintainer explained that whether the server creates sessions and whether it accepts such GET requests are independent decisions. Therefore, the client may still send GET requests to determine whether the server supports this capability.

Similarly, the increasing prominence of \textit{Dependency Error} in later periods may be associated with compatibility issues arising from evolving SDKs and third-party libraries. For example, in C\#-SDK Issue \#1556~\cite{csharp-sdk-1556} from May 2026, \texttt{Microsoft.Extensions.AI.Abstractions} removed the \texttt{AuthorizationToken} property starting from version 10.4.0, while the \texttt{Anthropic.SDK} library used by the client example still relied on the previous API. When the application loaded the updated dependency, \texttt{Anthropic.SDK} attempted to invoke the removed \texttt{get\_AuthorizationToken()} method, resulting in a \texttt{MissingMethodException}.

\begin{findingbox}
\textbf{Finding 4.}
The distributions of symptoms and root causes evolve over time. Connection Failure becomes more prominent in the final two periods, while Build Failure generally declines. Regarding root causes, Framework Usage Deviation and Dependency Error become more prominent, while Configuration Error generally declines. 
\end{findingbox}

\subsection{RQ4: Issue Discussion and Closure Characteristics}

\begin{figure}[tb]
    \centering
      \includegraphics[width=1\linewidth]{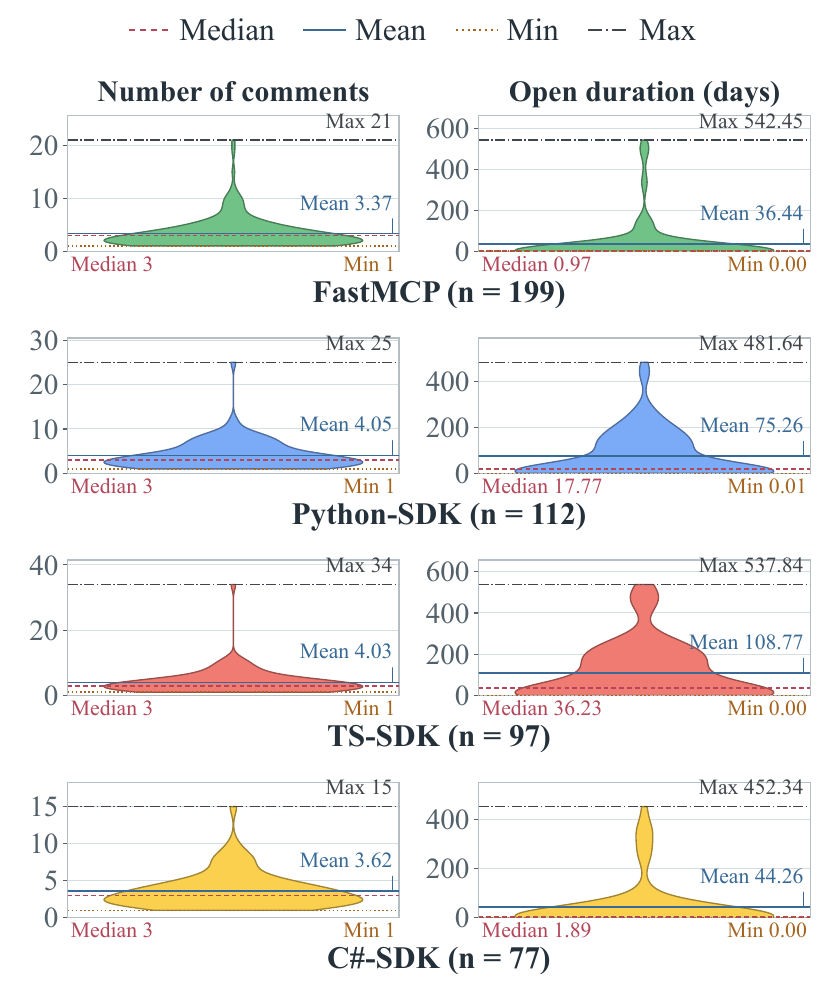}
      \captionsetup{skip=3pt}
      \caption{The distributions of issue comments and open durations across MCP frameworks.}
      \label{fig:comments_duration}
\end{figure}

Figure~\ref{fig:comments_duration} presents the distributions of comment counts and open durations for closed issues across the four MCP frameworks. Both metrics exhibit right-skewed distributions, with most issues concentrated at lower values and a small number extending to substantially higher values. 
Regarding discussion activity, all four frameworks have a median of three comments per issue, with mean values ranging from 3.37 to 4.05. Maximum comment counts range from 15 in C\#-SDK to 34 in TypeScript-SDK, indicating that some issues involve considerably more discussion than typical cases.

In contrast, open durations vary considerably across frameworks. FastMCP and C\#-SDK exhibit relatively short median durations of 0.97 and 1.89 days, respectively, whereas Python-SDK and TypeScript-SDK have substantially longer medians of 17.77 and 36.23 days. Mean durations range from 36.44 to 108.77 days, while maximum durations range from 452.34 to 542.45 days. Such variation may be associated with differences in repository organization and issue management practices~\cite{jarczyk2018surgical}. 
Among the 103 issues with documented fixes evaluated in RQ5, six Python-SDK issues remain open for approximately two to seven months after the community provides explicit fixes. This observation suggests that issue closure duration may overestimate the time developers wait for a solution.

\begin{findingbox}
\textbf{Finding 5.}
Issue discussion activity is relatively consistent across the four MCP frameworks, with a median of three comments per issue. However, closure durations vary substantially, with FastMCP and C\#-SDK exhibiting shorter median durations than Python-SDK and TypeScript-SDK.
\end{findingbox}

\section{RQ5: LLM-based Issue Resolution}

\begin{figure*}[tb]
    \centering
      \includegraphics[width=1\linewidth]{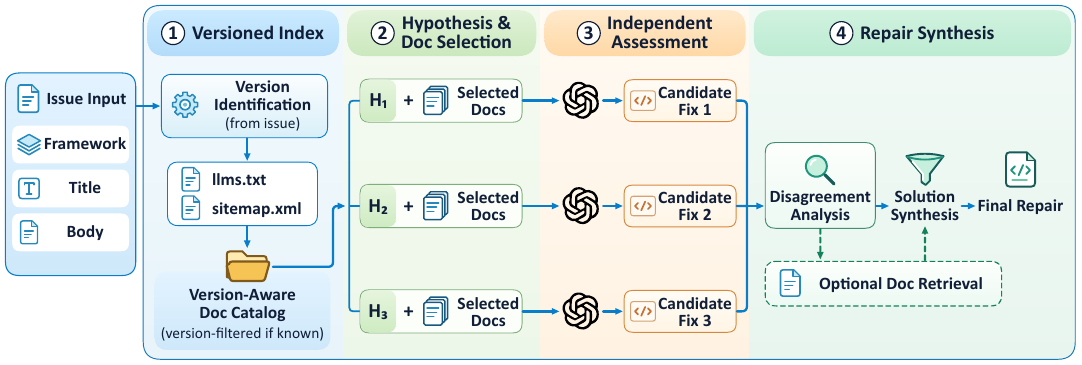}
      \captionsetup{skip=3pt}
      \caption{The four-stage workflow of MCPFix.}
      \label{fig:mcpfix_overview}
\end{figure*}


Our empirical findings reveal that similar symptoms may arise from different root causes (RQ3), suggesting the need to consider multiple root cause hypotheses. Framework usage deviations and configuration errors collectively account for 42.9\% of issues, while dependency and version errors account for another 16.9\% (RQ2). These findings highlight the importance of understanding framework behavior, configuration requirements, and version compatibility when generating fix recommendations. Moreover, resolving these issues often involves community discussions, and some issues remain open for extended periods (RQ4). We therefore investigate whether LLMs can provide timely and accurate fix recommendations by independently assessing multiple root cause hypotheses against version-relevant official framework documentation. 

\subsection{MCPFix}

To this end, we propose \textit{MCPFix}, a documentation-guided strategy for generating fix recommendations for MCP application development issues. Its core idea is to independently examine multiple root cause hypotheses using official documentation, which provides technical information about framework behavior, API usage, configuration options, and version-specific constraints.

To facilitate access to relevant documentation, \textit{MCPFix} leverages machine-readable documentation indexes, such as \texttt{llms.txt}, which provides structured documentation links for LLMs, and \texttt{sitemap.xml}, which lists available website URLs. For example, the MCP Python SDK provides a documentation homepage~\cite{mcpPythonDocs} and a version-specific \texttt{llms.txt} index~\cite{mcpPythonV1Index}. Such indexes allow the LLM to directly select relevant documentation pages rather than navigating through hyperlinks from the documentation homepage.

As illustrated in Figure~\ref{fig:mcpfix_overview}, \textit{MCPFix} consists of four stages. All stages use the same LLM, and each model call receives the complete original issue report.

\textbf{1) Versioned Index.}
\textit{MCPFix} first identifies the framework version from the issue report and constructs a candidate documentation index using the official \texttt{llms.txt} or \texttt{sitemap.xml}. If the version is clearly specified, \textit{MCPFix} retains only the documentation entries corresponding to that version; otherwise, it retains entries for all available framework versions.

\textbf{2) Hypothesis \& Doc Selection.}
Based on the issue report and the candidate documentation index, \textit{MCPFix} generates one to three root cause hypotheses. For each hypothesis, the LLM selects up to three relevant documentation pages from the index to examine the corresponding framework features, APIs, or configuration options. We allow the number of hypotheses to vary with diagnostic ambiguity and limit both the number of hypotheses and the pages per hypothesis to balance diagnostic coverage and inference costs. 

\textbf{3) Independent Assessment.}
\textit{MCPFix} retrieves the full content of the selected documentation pages and invokes the LLM separately for each hypothesis without exposing it to other assessment results. This design aims to avoid premature commitment to a single explanation and preserve alternative hypotheses for subsequent comparison. The model examines whether the hypothesized root cause can explain the reported failure based on documented framework behavior and usage requirements. It then generates a candidate fix and specifies its applicability conditions, taking into account the documented APIs, configuration options, and version constraints. 

\textbf{4) Repair Synthesis.}
\textit{MCPFix} compares the candidate fixes and identifies technical disagreements that may affect the final repair decision. If the available documentation is insufficient, the model may retrieve up to three previously unattempted documentation pages in one supplementary retrieval round. Finally, based on the original issue report, candidate fixes, and relevant documentation, \textit{MCPFix} excludes recommendations inconsistent with documented framework behavior or version requirements and combines compatible repair steps into a final fix recommendation.

\subsection{Experimental Setup}

\textbf{Data Selection.}
Two annotators independently review the MCP issues classified in the preceding analysis and assess whether each issue satisfies two inclusion criteria: (1) the issue body clearly describes the reported failure or provides a minimal reproducible example; and (2) the issue discussion contains an explicit fix or corrected code. The first criterion ensures that the issue report provides sufficient information for the model to analyze the failure, while the second provides a reference solution for evaluation. Each annotator independently makes an inclusion or exclusion decision for every issue. We measure inter-annotator agreement on these decisions using Cohen's kappa ($\kappa = 0.78$). For disagreements, a third author reviews the issue body and discussion and consults with both annotators to reach a consensus on the final decision.

Our experimental dataset comprises 103 issues across three frameworks, with 63 from FastMCP, 22 from Python-SDK, and 18 from TypeScript-SDK. We exclude the C\# SDK because its official documentation lacks an index in either \texttt{llms.txt} or \texttt{sitemap.xml} format. The median numbers of comments for these three frameworks are 3, 4, and 3, respectively, while their median open durations are 1.13, 10.05, and 26.46 days. 

\textbf{Baselines.}
We select three LLMs, GPT-5.4, Gemini-3.5-Flash-Lite, and Qwen3.5-Plus, to evaluate fix recommendation generation across different models. To reduce randomness, we use the lowest temperature setting supported by each model. We consider three baselines:

\begin{itemize}
    \item \textbf{\textit{Base}:} The model receives only the framework name, issue title, and issue body. It is instructed to generate concrete fix steps and provide code examples when appropriate.

    \item \textbf{\textit{Link}:} In addition to the \textit{Base} inputs, the model receives the official framework documentation homepage and a page-reading tool. Starting from the homepage, the model navigates through hyperlinks to retrieve relevant documentation. The tool returns page content, code blocks, and hyperlinks without search functionality. Each issue allows up to ten tool calls.

    \item \textbf{\textit{Index}:} Using the same versioned documentation index as \textit{MCPFix}, the model selects up to ten distinct documentation pages relevant to the issue in a single pass. It then generates a fix recommendation based on the original issue report and the full contents of the retrieved pages.
\end{itemize}

Comparing \textit{Base} with \textit{Link} examines the benefit of providing access to official documentation, while comparing \textit{Link} with \textit{Index} examines the benefit of index-based documentation retrieval over hyperlink-based navigation. Finally, \textit{Index} provides the closest comparison with MCPFix because both approaches use the same version-aware documentation index. Their comparison examines the additional benefit associated with organizing document retrieval and reasoning around multiple independently assessed hypotheses.

\textbf{Evaluation Criteria.}
Since reproducing the original runtime environments, dependency versions, and external services of all issues is challenging, we use community-documented fixes as reference solutions to provide a consistent basis for evaluation. For each issue, two annotators identify the key operations in the reference fix based on the explicit solution or corrected code provided in the issue discussion. A generated answer is labeled correct if its final textual explanation or code example fully captures the key operations required by the reference fix; otherwise, it is labeled incorrect. 

We use \emph{Fix Recommendation Accuracy} as the primary evaluation metric, defined as the proportion of generated answers labeled correct among the evaluated issues. This metric measures agreement with community-documented reference fixes rather than successful repair verified through execution. The two annotators independently evaluate each final model answer using these criteria. We measure their agreement using Cohen's kappa ($\kappa = 0.82$). For disagreements, a third author reviews the model output and the corresponding reference fix and discusses the case with both annotators to reach a consensus on the final evaluation.

\subsection{Results}

\begin{figure}[tb]
    \centering
    \includegraphics[width=1\linewidth]{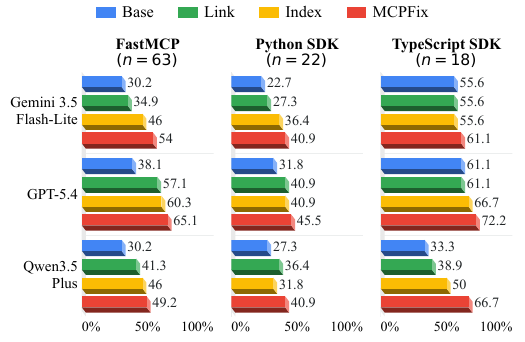}
    \captionsetup{skip=3pt}
    \caption{Fix recommendation accuracy of \textit{Base}, \textit{Link}, \textit{Index}, and \textit{MCPFix} across the three MCP frameworks.}
    \label{fig:fix}
\end{figure}

\begin{table}[t]
\centering
\caption{The fix recommendation accuracy for each model and method.}
\label{tab:fix_result}
\setlength{\tabcolsep}{3pt}
\resizebox{\columnwidth}{!}{%
\begin{tabular}{@{}lcccc@{}}
\toprule
\textbf{Model} & \textbf{\textit{Base}} & \textbf{\textit{Link}} & \textbf{\textit{Index}} & \textbf{\textit{MCPFix}} \\
\midrule
Gemini-3.5-Flash-Lite & 34 (33.01\%) & 38 (36.89\%) & 47 (45.63\%) & 54 (52.43\%) \\
GPT-5.4               & 42 (40.78\%) & 56 (54.37\%) & 59 (57.28\%) & 64 (62.14\%) \\
Qwen3.5-Plus          & 31 (30.10\%) & 41 (39.81\%) & 45 (43.69\%) & 52 (50.49\%) \\
\bottomrule
\end{tabular}%
}
\end{table}

\begin{table}[t]
    \centering
    \caption{The fix recommendation accuracy (\%) across root causes using GPT-5.4.}
    \label{tab:rq5_root_cause}
    \footnotesize
    \setlength{\tabcolsep}{1.5pt}
    \renewcommand{\arraystretch}{1.2}
    \begin{tabular*}{\columnwidth}
        {@{\extracolsep{\fill}}lrrrrr@{}}
        \toprule
        Root Cause & \#Issues & Base & Link & Index & MCPFix \\
        \midrule
        Framework Usage Deviation
        & 17 & 47.1 & 35.3 & 52.9 & 47.1 \\
        Configuration Error
        & 30 & 40.0 & 60.0 & 40.0 & 53.3 \\
        Server Implementation Error
        & 25 & 32.0 & 52.0 & 60.0 & 64.0 \\
        Client Implementation Error
        & 9 & 66.7 & 66.7 & 77.8 & 77.8 \\
        Transport Error
        & 10 & 50.0 & 80.0 & 100.0 & 90.0 \\
        Dependency Error
        & 9 & 11.1 & 22.2 & 33.3 & 55.6 \\
        Version Error
        & 1 & 0.0 & 100.0 & 100.0 & 100.0 \\
        Third-Party Application Error
        & 2 & 100.0 & 100.0 & 100.0 & 100.0 \\
        \midrule
        Overall & 103 & 40.8 & 54.4 & 57.3 & 62.1 \\
        \bottomrule
    \end{tabular*}
\end{table}

Table~\ref{tab:fix_result} compares \textit{Base}, \textit{Link}, \textit{Index}, and \textit{MCPFix} on the same 103 issues from FastMCP, Python-SDK, and TypeScript-SDK. When relying solely on issue information, the three LLMs achieve fix recommendation accuracies ranging from 30.10\% to 40.78\%. Providing access to official documentation through \textit{Link} improves accuracy across all three models, with relative improvements of 11.76\%--33.33\% over \textit{Base}. Replacing hyperlink-based navigation with index-based documentation retrieval further improves accuracy, with \textit{Index} achieving accuracies ranging from 43.69\% to 57.28\%. These results suggest that both access to official documentation and the retrieval strategy influence fix recommendation accuracy.

Building on index-based documentation retrieval, \textit{MCPFix} achieves the highest overall accuracy for all three LLMs, reaching 52.43\% for Gemini-3.5-Flash-Lite, 62.14\% for GPT-5.4, and 50.49\% for Qwen3.5-Plus. Compared with \textit{Base}, \textit{Link}, and \textit{Index}, \textit{MCPFix} achieves relative accuracy improvements of 52.38\%--67.74\%, 14.29\%--42.11\%, and 8.47\%--15.56\%, respectively. The improvements over \textit{Index}, which uses the same documentation indexing procedure, suggest the potential benefit of hypothesis-driven analysis and repair synthesis.

Figure~\ref{fig:fix} further presents the accuracy of each method across individual model--framework combinations. \textit{MCPFix} achieves the highest accuracy in all nine combinations. On FastMCP, which accounts for the largest portion of the evaluation dataset, \textit{MCPFix} improves accuracy over \textit{Index} by 8.0, 4.8, and 3.2 percentage points for Gemini-3.5-Flash-Lite, GPT-5.4, and Qwen3.5-Plus, respectively.

To examine how fix recommendation effectiveness varies across root causes, we focus on GPT-5.4, which achieves the highest overall accuracy among the three LLMs under all four strategies. As shown in Table~\ref{tab:rq5_root_cause}, \textit{MCPFix} improves accuracy over \textit{Base} from 32.0\% to 64.0\% for \textit{Server Implementation Error} and from 11.1\% to 55.6\% for \textit{Dependency Error}. However, \textit{Index} outperforms \textit{MCPFix} for \textit{Framework Usage Deviation} and \textit{Transport Error}, while \textit{Link} achieves the highest accuracy for \textit{Configuration Error}. These results suggest that the benefits of hypothesis-driven assessment vary across root causes. Given the limited sample sizes of several categories, these comparisons are exploratory.

In terms of runtime, \textit{MCPFix} takes an average of 51.34 seconds per issue with Gemini-3.5-Flash-Lite, 132.56 seconds with GPT-5.4, and 188.70 seconds with Qwen3.5-Plus across the 103 evaluation issues. Given that resolving MCP development issues often involves multiple rounds of discussion and troubleshooting, such runtimes appear reasonable for assisting developers in practice.

\begin{table}[t]
\centering
\caption{The fix recommendations for Python SDK Issue~\#1275 (Gemini-3.5-Flash-Lite).}
\label{tab:case_1275}
\small
\renewcommand{\arraystretch}{1.08}
\begin{tabularx}{\linewidth}
  {@{}l@{\hspace{0.8em}}>{\raggedright\arraybackslash}X@{}}
\toprule
\textbf{Item} & \textbf{Description or recommendation} \\
\midrule
\textbf{Issue}
  & The server works with one Uvicorn worker but intermittently
    returns HTTP 400 with two. \\
\midrule
\textbf{Reference Fix}
  & Set \texttt{stateless\_http=True} when creating the
    \texttt{FastMCP} instance. \\
\midrule
\textbf{\textit{Base}}
  & Run Uvicorn with \texttt{--workers 1}. To scale on ECS,
    deploy multiple tasks behind a load balancer. \\
\midrule
\textbf{\textit{Link}}
  & Configure \texttt{RequestStateSecurity} with a shared key
    and use the same server name across workers. \\
\midrule
\textbf{\textit{Index}}
  & Run \texttt{mcp.session\_manager.run()} within the Starlette
    application lifespan to initialize the session manager. \\
\midrule
\textbf{\textit{MCPFix}}
  & Set \texttt{stateless\_http=True} to enable stateless HTTP and
    \texttt{json\_response=True} to return JSON responses.
    Alternatively, configure sticky sessions so that requests from
    the same client reach the same worker. \\
\bottomrule
\end{tabularx}
\end{table}

\textbf{Case Study.}
Table~\ref{tab:case_1275} presents Python-SDK Issue~\#1275~\cite{python-sdk-1275}, including the reported problem, the community-confirmed fix, and the recommendations generated by the four approaches. The issue received nine comments and took 10.94 days to close. In this issue, an MCP server works correctly with a single Uvicorn worker but intermittently returns HTTP 400 when the number of workers increases to two. 

Using Gemini-3.5-Flash-Lite, \textit{MCPFix} identifies the key fix, \texttt{stateless\_http=True}, which matches the community-confirmed solution. Specifically, \textit{MCPFix} identifies MCP Python SDK version~1.12.3 from the issue report and selects relevant pages from the official v1 documentation index~\cite{mcpPythonV1Index}. It considers two possible explanations for the intermittent errors. The first is that a follow-up request reaches a worker that does not hold the session state established by another worker. This branch consults \emph{Building Servers}~\cite{mcpPythonV1Servers} and \emph{Protocol Features}~\cite{mcpPythonV1Protocol} and identifies stateless HTTP as a candidate fix based on the configuration described in \emph{Building Servers}. The second is that the custom path-rewriting middleware interferes with routing when the MCP application is mounted in Starlette. This branch consults \emph{Building Servers} and \emph{Authorization}~\cite{mcpPythonV1Auth}, but finds insufficient evidence to attribute the errors to path rewriting. To clarify how the transport handles session errors, \textit{MCPFix} subsequently consults \emph{Low-Level Server}~\cite{mcpPythonV1LowLevel} and the \emph{API Reference}~\cite{mcpPythonV1API}. Its final answer recommends setting \texttt{stateless\_http=True} and \texttt{json\_response=True}. It also offers sticky sessions as an alternative so that requests from the same client reach the same worker.

\textit{Base} recommends reducing the server to a single worker and scaling on ECS by deploying multiple tasks behind a load balancer. \textit{Link} starts from the official MCP Python SDK documentation homepage~\cite{mcpPythonDocs} and suggests sharing the request-state security key and server name across workers. \textit{Index} starts from the same v1 documentation index as \textit{MCPFix} and recommends running the session manager within the Starlette application lifespan. Of the four approaches, only \textit{MCPFix} recommends enabling stateless HTTP, allowing requests to be handled without relying on session state stored by a particular worker.

\begin{findingbox}
\textbf{Finding 6.}
Access to official documentation improves fix recommendation accuracy across all three LLMs, with index-based retrieval yielding further improvements over hyperlink-based navigation. \textit{MCPFix} achieves the highest overall accuracy on the 103 issues, with relative improvements of 52.38\%–67.74\% over \textit{Base}, 14.29\%--42.11\% over \textit{Link}, and 8.47\%--15.56\% over \textit{Index}.
\end{findingbox}

\section{Discussion}

\subsection{Implications for Developers}

\textbf{Understanding MCP Framework API Conventions and Execution Mechanisms.}
Framework Usage Deviation is the most common root cause, accounting for 23\% of all issues, with approximately 66\% of these issues exhibiting Functional Failure. This suggests that developers may encounter problems not only because of incorrect API usage but also because of misunderstandings of framework defaults, design conventions, and execution mechanisms. For example, tool invocation, resource access, and client sessions in MCP follow specific behavioral conventions that may differ from similar interfaces in traditional applications. Therefore, developers should understand these core concepts before implementing MCP applications, particularly the distinction between Tools and Resources, client--server interactions, and session lifecycles. For higher-level frameworks such as FastMCP, developers should also pay attention to the behavior of the underlying SDK rather than inferring framework behavior solely from example code.

\textbf{Checking Configurations and Dependency Versions Before Deployment.}
Configuration Error and Dependency Error account for 20\% and 11\% of root causes, respectively, while 78.4\% of Build Failure issues are associated with dependency, version, or configuration problems. MCP applications typically involve multiple configuration points, including server startup parameters, client connection settings, runtime environments, and third-party library versions. Incorrect settings at any of these points may prevent an application from starting or operating correctly. Developers should therefore manage server startup parameters, client connection configurations, and runtime environments consistently, and verify version compatibility between MCP SDKs and third-party dependencies during installation and deployment.

\textbf{Prioritizing Common Root Causes Based on Reported Symptoms.}
RQ3 shows that different symptoms are associated with different predominant root causes. Dependency, version, and configuration errors collectively account for 78.4\% of Build Failure issues, while Configuration Error, Framework Usage Deviation, and Third-Party Application Error collectively account for 67.3\% of Connection Failure issues. Therefore, when an application fails to build or install, developers can first examine dependency installation, version constraints, and build configurations. When a client cannot connect to a server, they should prioritize checking connection settings, framework-specific communication requirements, and the host application’s MCP integration. Using the observed root cause frequencies to guide initial diagnosis can help narrow the scope of fault localization.

\subsection{Implications for Framework Maintainers and Protocol Designers}

\textbf{Providing Clearer and More Actionable Diagnostic Information.}
Functional Failure and Connection Failure account for 48\% and 23\% of all symptoms, respectively, representing approximately 71\% in total. However, functional failures may originate from different components, making it difficult to identify the source of a problem from the observed error alone. Framework maintainers can improve error messages by explicitly identifying the failure stage, such as client initialization, server connection, tool parameter validation, or resource access, and providing relevant configuration options, API names, and troubleshooting guidance. Protocol designers may further consider standardizing error information exchanged between clients and servers to support more consistent diagnostics across MCP SDKs implemented in different programming languages.

\textbf{Integrating Configuration and Compatibility Checks into Frameworks.}
Configuration Error is the second most common root cause, accounting for 20\% of all issues, and is also a major contributor to Connection Failure and Build Failure. Framework maintainers can introduce automated checks during application startup or client connection establishment to verify required parameters, server addresses, transport mechanisms, and dependency versions. For example, when the transport mechanism configured by a client is incompatible with that supported by the server, the framework could report the specific configuration mismatch instead of returning a generic connection failure.

\textbf{Providing Machine-Readable and Version-Aware Technical Documentation.}
 RQ5 shows that \textit{Link} improves overall fix recommendation accuracy over \textit{Base} for all three LLMs, and \textit{Index} further improves accuracy over \textit{Link}. \textit{MCPFix} uses the same versioned documentation index as \textit{Index} and achieves the highest overall accuracy. Since \textit{MCPFix} relies on official documentation indexes such as \texttt{llms.txt} or \texttt{sitemap.xml} to construct its candidate documentation catalog, framework maintainers can improve machine-readable documentation indexes and clearly associate APIs and configuration instructions with their corresponding SDK versions. Such documentation support can help LLMs locate official technical information relevant to specific development issues.

\subsection{Implications for Researchers}

\textbf{Investigating Cross-Component Root Cause Diagnosis for MCP Applications.}
RQ3 reveals many-to-many relationships between symptoms and root causes: Functional Failure is associated with all nine identified root causes, excluding Unknown, while Configuration Error can manifest as all seven symptom categories. This indicates that a single error message or logs from an individual component may be insufficient to identify the underlying cause of a problem. Future research can jointly analyze client requests, server responses, tool invocation parameters, configuration files, and runtime logs to develop diagnostic approaches that correlate information across components. For example, when a tool invocation fails, a diagnostic system could distinguish whether the problem originates from incorrect arguments generated by an LLM, improper argument handling by the client, or an error in the server-side tool implementation, thereby providing more specific root cause assessments and supporting evidence.

\textbf{Investigating LLM-Based Fix Recommendation Generation Using Multiple Hypotheses and Documentation.}
RQ5 shows that, on the same 103 issues, \textit{MCPFix} improves overall fix recommendation accuracy by 52.38\%–67.74\% relative to \textit{Base} and outperforms \textit{Link} and \textit{Index} across all three LLMs. These findings suggest that combining multiple root cause hypotheses with official documentation is a promising direction for generating fix recommendations. Future research can further investigate how to generate alternative root cause hypotheses from issue reports, retrieve relevant documentation for each hypothesis, identify conflicts among candidate fixes, and synthesize actionable repair steps supported by technical evidence.

\subsection{Threats to Validity}

\textbf{Internal Validity.} 
\noindent\textit{(1) Issue Annotation.}
GitHub issue descriptions and discussions may be incomplete, potentially affecting the identification and classification of symptoms and root causes. To mitigate this threat, we establish explicit selection and classification criteria, employ two authors for independent screening and annotation, and refine the taxonomies through pilot annotation and iterative validation. In the final round, Cohen's kappa reaches 0.89 for symptom classification and 0.81 for root cause classification. Disagreements are resolved through discussion with a third author until consensus is reached. 
\noindent\textit{(2) Training Data Contamination.}
Most reference fixes appeared in public GitHub discussions before the three models were released and may have been included in their training data. The Gemini-3.5-Flash-Lite model card reports a knowledge cutoff at month-level precision and notes that knowledge coverage varies by domain. We could not verify a specific knowledge cutoff for Qwen3.5-Plus in its official documentation. We therefore limit the cutoff-based comparison to GPT-5.4, which has a reported knowledge cutoff of August 31, 2025. We group all 103 issues by the earliest verifiable public evidence of their reference fixes. Using \textit{Base}, GPT-5.4 achieves an accuracy of 36.92\% (24/65) for issues whose reference fixes were publicly available on or before the cutoff and 47.37\% (18/38) for those whose reference fixes became available afterward. Although we observe no accuracy advantage for issues with earlier reference fixes, differences in group size and framework composition limit our ability to rule out training data contamination. 
\noindent\textit{(3) Documentation Availability.}
Official documentation evolves as frameworks introduce new features and clarify existing behavior. Despite version-aware filtering, the documentation retrieved during our experiments may contain information unavailable when an issue was originally reported. 
\noindent\textit{(4) Inference Budget and Model Variability.}
Differences in model invocations and documentation retrieval procedures between \textit{MCPFix} and the baselines may contribute to the observed performance gains. Moreover, each method is executed once per issue for each model. Although we use the lowest supported temperature, variability across repeated executions remains unexplored.

\textbf{External Validity.} 
\noindent\textit{(1) Repository Selection.}
This study examines four open-source MCP SDK and framework repositories: FastMCP, Python-SDK, TypeScript-SDK, and C\#-SDK. We select these repositories based on their numbers of candidate issues to obtain sufficient samples for classification and statistical analysis. Other SDKs, community-developed frameworks, and commercial MCP applications may exhibit different issue characteristics. As the MCP ecosystem evolves, we plan to extend our analysis to additional repositories. 
\noindent\textit{(2) Issue Selection.}
Restricting our dataset to closed issues with at least one comment may underrepresent unresolved problems and issues receiving limited community attention. Excluding issues directly linked to pull requests may also omit some application development problems involving upstream changes. Furthermore, recently reported issues have had less time to reach closure by the data collection cutoff, potentially affecting the observed temporal distributions. 
\noindent\textit{(3) Evaluation Scope.}
The evaluation of \textit{MCPFix} requires issues with clear problem descriptions and explicitly documented fixes, as well as frameworks with accessible documentation indexes. These requirements limit our experimental dataset to 103 of the 485 issues, covering FastMCP, Python-SDK, and TypeScript-SDK. The effectiveness of \textit{MCPFix} may vary across other frameworks, development problems, and LLMs. Future work will expand the evaluation to a broader range of issues and frameworks.

\textbf{Construct Validity.} 
\noindent\textit{(1) Fix Recommendation Accuracy.}
Reconstructing the original runtime environments, dependency versions, and external services for all issues is challenging. We therefore use community-documented fixes as reference solutions. Fix Recommendation Accuracy measures whether a generated answer reproduces the key operations of a documented fix. Alternative valid solutions may be classified as incorrect, while matching a reference fix does not guarantee successful execution or the correctness of additional recommendations. Future work will incorporate execution-based validation when reproducible environments are available. 
\noindent\textit{(2) Issue Closure Duration.}
Issue closure duration may be influenced by repository maintenance practices and administrative delays. As observed in RQ4, some issues remain open for several months after explicit fixes become available. Accordingly, we interpret closure duration as a measure of the issue lifecycle, which may overestimate the time developers wait for a solution.

\section{Related Work}
\subsection{Empirical Studies on Developer-Encountered Bugs in AI Applications}

\begin{table*}[t]
\centering
\caption{Comparison of Empirical Studies on MCP Bugs and Development Issues.}
\label{tab:mcp_studies_comparison}
\footnotesize
\renewcommand{\arraystretch}{1.15}
\setlength{\tabcolsep}{2pt}

\begin{tabularx}{\textwidth}{
    @{}
    >{\raggedright\arraybackslash}p{2.3cm}
    >{\raggedright\arraybackslash}p{1.8cm}
    >{\raggedright\arraybackslash}p{2.2cm}
    >{\raggedright\arraybackslash}p{4.5cm}
    >{\raggedright\arraybackslash}X
    @{}
} 
\toprule
\textbf{Study} &
\textbf{Repositories} &
\textbf{Issues \& PR Handling} &
\textbf{Problem Scope} &
\textbf{Bug/Fault Categories} \\
\midrule

\makecell[tl]{He et al.~\cite{he2026understanding}\\
\textit{TOSEM 2026}} &
4 MCP SDKs/frameworks &
535 issues with merged PRs &
Internal Bugs in MCP SDKs/Frameworks &
Framework Implementation Defects;
Protocol \& Specification Violations;
Authentication \& Authorization Defects;
Integration \& Environment Errors;
Documentation \& Usability Defects;
Performance \& Resource Defects \\

\midrule

\makecell[tl]{Oyelayo et al.~\cite{oyelayo2026developer}\\
\textit{BoatSE 2026}} &
7 official MCP reference servers &
136 issues; 41 with linked repair PRs &
Bugs and integration issues in official MCP reference servers &
File Path and File System;
Data Validation and Type;
Tool Invocation, Visibility, and Behavior;
Configuration and Environment;
Documentation and Tool Description;
Connection and Communication;
Startup and Initialization;
Timezone;
Crashes and Runtime Errors;
Build Errors;
Others \\

\midrule

\makecell[tl]{Taraghi et al.~\cite{taraghi2026real}\\
\textit{TOSEM 2026}} &
279 MCP server repositories &
407 closed issues; with or without linked PRs &
Development and integration faults in independently developed MCP servers &
Server Setting;
Server/Tool Configuration;
Server/Host Configuration;
Documentation;
General Programming \\

\midrule

\makecell[tl]{Owotogbe et al.~\cite{owotogbe2026taxonomy}\\
\textit{arXiv 2026}} &
473 MCP server repositories &
833 fault threads; with or without linked PRs &
Runtime faults in MCP server implementations &
Base Protocol;
Transport Layer;
Session Lifecycle;
State and Configuration;
Tool;
Resource;
Prompt;
Model Provider Integration;
Data and Schema;
Security;
Timeout and Cancellation \\

\midrule

Our Study &
4 MCP SDKs/frameworks &
485 closed issues without directly linked PRs &
\textbf{Problems encountered when developing MCP servers and clients using SDKs/frameworks and integrating them with hosts, LLMs, and third-party applications} &
Server Implementation Error;
\textbf{Client Implementation Error};
Transport Error;
\textbf{Third-Party Application Error};
\textbf{LLM Error};
Dependency Error;
Configuration Error;
Version Error;
\textbf{Framework Usage Deviation} \\

\bottomrule
\end{tabularx}
\end{table*}

Previous studies have investigated bugs and development issues encountered by developers when building applications using deep learning frameworks. Zhang et al.~\cite{zhang2018empirical} analyzed 175 bugs in TensorFlow programs, identifying their symptoms and root causes. Islam et al.~\cite{islam2019comprehensive} investigated 2,716 Stack Overflow posts and 500 bug-fixing commits related to five deep learning libraries, including Caffe, Keras, and TensorFlow, to characterize bug types and root causes. Humbatova et al.~\cite{humbatova2020taxonomy} analyzed 1,059 artifacts from applications using TensorFlow, Keras, and PyTorch to construct a taxonomy of deep learning faults. Cao et al.~\cite{cao2022understanding} examined 224 performance problems in TensorFlow and Keras applications, while Wang et al.~\cite{wang2023compatibility} investigated 352 compatibility issues in deep learning systems. Ma et al.~\cite{ma2025comprehensive} analyzed 849 GitHub issues from DeepSpeed, Megatron-LM, and Colossal-AI, identifying bug symptoms, root causes, and fix patterns in distributed deep learning applications.

More recently, researchers have extended this line of investigation to bugs and development issues encountered when building LLM-based applications using agent frameworks. Liu et al.~\cite{liu2026understanding} examined 3,864 closed GitHub issues from three AI agent framework repositories, constructing a taxonomy of engineering challenges and summarizing common solutions. Rehman et al.~\cite{rehman2026understanding} analyzed 944 relevant issues selected from 21 open-source LLM-based multi-agent systems, investigating reported problems, their causes, and solutions. Asgari et al.~\cite{asgari2026challenges} examined GitHub issues and Stack Overflow discussions related to AI agent frameworks, identifying challenges in dependency management, retrieval, orchestration, and runtime reliability. Islam et al.~\cite{islam2026agents} further investigated bugs in LLM agent applications developed using multiple frameworks, characterizing their root causes and affected components.

While these studies provide insights into developer-encountered problems in deep learning and LLM-based agent applications, they do not specifically characterize the development and integration challenges arising from the use of MCP SDKs and frameworks, particularly those involving interactions among MCP clients, servers, host applications, LLMs, and third-party components.

\subsection{Research on the MCP Ecosystem and Applications}

Since its introduction in November 2024, MCP has attracted increasing research attention. Existing studies have investigated MCP protocol architecture and ecosystem analysis~\cite{hou2026model}, software quality and maintainability~\cite{hasan2025model}, agent capability evaluation~\cite{liu2025mcpeval}, and security vulnerabilities and defenses~\cite{li2025we,jing2025mcip,wang2026mcptox,li2026confused,song2026beyond}.

More closely related to our work, several studies have investigated bugs and development issues in the MCP ecosystem through empirical analyses of GitHub issues. Table~\ref{tab:mcp_studies_comparison} summarizes their differences from our study. He et al.~\cite{he2026understanding} investigated bugs within MCP development frameworks themselves, analyzing their symptoms, root causes, and repair characteristics. In contrast, our study focuses on problems encountered by developers when using MCP SDKs and frameworks, rather than defects in the SDKs and frameworks themselves.

Other studies have investigated issues reported in MCP server repositories. Oyelayo et al.~\cite{oyelayo2026developer} analyzed 136 GitHub issues from seven official MCP reference servers, identifying common development challenges and examining their resolution effort. Taraghi et al.~\cite{taraghi2026real} investigated 407 MCP-related issues from 279 Python-based MCP server repositories, constructing a fault taxonomy and validating it through a practitioner survey. Owotogbe et al.~\cite{owotogbe2026taxonomy} analyzed 833 runtime fault threads from 473 MCP server repositories, developing a taxonomy of runtime faults.

While prior studies primarily investigate framework-internal defects or faults in MCP server implementations, our study focuses on problems encountered by developers using MCP SDKs and frameworks to build and integrate applications. Such problems may arise even when the underlying framework functions as intended and may require changes to application code, configuration, or framework usage. Compared with the taxonomies in prior studies, our taxonomy further distinguishes \textit{Client Implementation Error}, \textit{Third-Party Application Error}, \textit{LLM Error}, and \textit{Framework Usage Deviation} as separate root cause categories. We further distinguish general software engineering factors from MCP component-related factors and examine how symptom--root cause associations can help developers narrow down potential causes. Building on these findings, we propose \textit{MCPFix}, a documentation-guided strategy that considers multiple root cause hypotheses to generate fix recommendations.

\subsection{LLM-Based Issue Resolution and Documentation-Guided Debugging}

Recent studies have explored LLM-based issue resolution and automated program repair. SWE-agent~\cite{yang2024swe} enables LLMs to navigate repositories, modify code, and execute tests, while ChatRepair~\cite{xia2024automated} incorporates test feedback to guide patch generation. Other studies leverage documentation to assist software development. DocPrompting~\cite{zhou2022docprompting} retrieves relevant documentation for code generation, and RepoRepair~\cite{pan2026reporepair} uses LLM-generated code documentation for fault localization and program repair.

More closely related to our work, DebugMate~\cite{modi2025debugmate} generates multiple root cause hypotheses using technical documentation, source code, and historical incidents to diagnose production issues. In contrast, \textit{MCPFix} targets MCP application development issues where access to application code and runtime environments may be limited. Given an issue report, \textit{MCPFix} selects version-relevant official framework documentation for each hypothesis, independently assesses the hypotheses, and synthesizes compatible fixes involving application code, configuration, or framework usage.

\section{Conclusion}
In this study, we analyze 485 developer-reported GitHub issues from four MCP SDK and framework repositories, construct taxonomies of symptoms and root causes, and investigate their distributions, associations, and temporal evolution. Our findings show that MCP application development issues arise not only from MCP-related components but also from common software engineering challenges, including framework usage deviations, configuration errors, and dependency incompatibilities. Moreover, similar symptoms may originate from different root causes. We further propose \textit{MCPFix}, which combines multiple root cause hypotheses with official documentation to generate fix recommendations. Experimental results show that \textit{MCPFix} achieves higher overall fix recommendation accuracy than all three baselines across all three LLMs. These findings provide empirical evidence to support issue diagnosis in MCP applications, improvements in framework usability, and research on LLM-assisted development tools.

\section{Data Availability Statement} 
The replication package~\cite{replicationpackage} includes the issue collection scripts, the final annotated dataset and its annotation guidelines, and the scripts used for statistical testing.


\bibliographystyle{IEEEtran}
\bibliography{ref}

\newpage

 




\vfill

\end{document}